\documentclass[conference]{IEEEtran}

\usepackage{amsmath,amssymb}
\usepackage{graphicx}
\usepackage{booktabs}
\usepackage{xcolor}
\usepackage{cite}
\usepackage{iftex}
\ifXeTeX\usepackage{fontspec}\fi

\begin{document}
\setlength{\textfloatsep}{8pt plus 2pt minus 2pt}
\setlength{\dbltextfloatsep}{8pt plus 2pt minus 2pt}
\setlength{\floatsep}{6pt plus 2pt minus 2pt}
\setlength{\intextsep}{8pt plus 2pt minus 2pt}
\setlength{\abovedisplayskip}{5pt plus 1pt minus 2pt}
\setlength{\belowdisplayskip}{5pt plus 1pt minus 2pt}
\setlength{\abovedisplayshortskip}{3pt plus 1pt minus 1pt}
\setlength{\belowdisplayshortskip}{3pt plus 1pt minus 1pt}

\title{Grid-Aware Scheduling of Data Center Cooling and On-Site Batteries Using an Electro-Thermal Model}

\author{\IEEEauthorblockN{Jillian Zitcovich, Larry Pileggi, Aayushya Agarwal}
\IEEEauthorblockA{Electrical and Computer Engineering\\ Carnegie Mellon University }}

\maketitle

\begin{abstract}
As data center demand outpaces distribution grid upgrades, maintaining reliable power delivery to all customers is becoming increasingly challenging. Cooling accounts for a substantial share of data center demand, while behind-the-meter batteries provide additional flexibility to dynamically shift electricity consumption. Together, cooling setpoint adjustments and battery scheduling offer opportunities to adapt data center demand to grid conditions, but exploiting this flexibility requires models that capture the coupled grid, electrical, and thermal dynamics and operating constraints.
This paper presents a unified electro-thermal framework that captures interactions between the distribution grid, data center cooling systems, and behind-the-meter batteries. A dynamic thermal model of data center cooling and workload behavior is coupled with a quasi-steady-state three-phase distribution grid model, jointly solving feeder voltages, data center temperatures, and data center power draw, including battery charging, at each time step.
On a 393-node feeder serving 12 data centers, optimized cooling setpoints and coordinated battery scheduling eliminate voltage violations throughout the day. On a second feeder serving a 3.83~MW data center, joint cooling and battery optimization reduces the voltage violations from 141 five-minute time points to zero. Finally, an inverse capacity-expansion study shows that coordinated cooling and battery optimization increases the maximum supportable IT load by more than 25\% on both feeders while maintaining grid voltage and thermal limits.
\end{abstract}


\section{Introduction}
Data centers are among the fastest-growing electricity loads, already accounting for approximately 4.7\% of U.S.\ electricity consumption in 2024~\cite{smith2026}. Upgrades to distribution networks cannot keep pace with data center expansion rates. Consequently, this has created challenges for the stable and reliable operation of the grid, particularly in maintaining frequency stability, voltage limits, and adequate phase margins. Accommodating AI data centers with feasible upgrades will require exploiting flexibility in both workloads and on-site resources. Cooling demand can be modulated through temperature setpoints within allowable limits, while behind-the-meter batteries can shift demand over time. Coordinating these resources, however, requires models that capture both grid and data center dynamics to ensure safe and reliable operation.

Prior work has examined several sources of data center flexibility. Wierman et al.~\cite{wierman2014} survey data center demand response, while Fu et al.~\cite{fu2020} coordinate IT and cooling control for frequency regulation. Takci et al.~\cite{takci2025} consider workload shifting, UPS storage, cooling, and thermal storage to quantify facility-level flexibility. Chen and Zhang~\cite{chen2025} address distribution voltage regulation through GPU frequency scaling, using computing demand as the control resource. Related work on thermostatically controlled loads establishes their potential for load following and regulation~\cite{callaway2009}, including formulations that account for distribution network constraints~\cite{coffman2022}. For data center cooling, Ngwerume et al.~\cite{ngwerume2026} introduce a closed-loop thermal model that distinguishes rack, room-air, building-mass, coolant, and heat-rejection temperatures. However, to our knowledge, these studies either do not model the behavior of the distribution network or do not model the thermal dynamics of the facility, leaving the impact of cooling setpoints and batteries on feeder voltages unexamined.

This paper addresses the challenge of fully exploiting flexibility across the distribution grid and AI data centers with an equivalent-circuit formulation that couples data center electro-thermal dynamics with grid electrical dynamics. This unified model captures the interactions between cooling setpoints, on-site batteries, and grid conditions, enabling their coordinated optimization. The main contribution is a single time-domain formulation that jointly schedules cooling setpoints and on-site batteries while enforcing three-phase feeder voltage and data center temperature limits.

We couple a temperature data center model, adapted from~\cite{ngwerume2026}, and a behind-the-meter battery model with the SUGAR3 three-phase Newton--Raphson power flow approach~\cite{pandey2019}. The resulting differential-algebraic equation (DAE) system couples quasi-steady-state feeder behavior with the slower thermal dynamics of the data center. We optimize cooling setpoints and battery schedules against voltage, room-air and rack temperature, and battery energy limits using time-domain adjoint sensitivities, which give the gradients in one backward sweep. A capacity-expansion study shows that coupling cooling and batteries to the grid raises the maximum supportable IT load by 26\% on the 12-data-center feeder (0.415 to 0.524~MW) and by 28\% at the larger site (2.99 to 3.83~MW).

\section{Electro-Thermal Circuit Model}\label{sec:model}
Data center IT loads generate heat that the electrically driven cooling infrastructure must remove, which makes cooling a substantial part of total demand. Thermal behavior evolves through continuous heat transfer, while electrical demand is set by control decisions and must be solved with the grid, so we represent each domain as interconnected equivalent circuits that are solved together. As shown in Fig.~\ref{fig:model}, the framework has three coupled components: the three-phase distribution grid, the facility's thermal dynamics, and the chiller controllers that translate thermal requirements into electrical demand, together with the battery.

\subsection{Distribution Grid}\label{sec:grid}
SUGAR3~\cite{pandey2019} models lines and transformers as linear circuit elements and constant-power loads as nonlinear current sources. In the frequency domain, the network equations form two coupled circuits for the real and imaginary parts of the node voltages and currents, and Kirchhoff's current law at each node gives the current--voltage (I--V) power flow equations, solved at each time point by Newton's method~\cite{pandey2019,foster2022}. A constant-power load $(P,Q)$ draws the real and imaginary currents $I_{\mathrm r}=(PV_{\mathrm r}+QV_{\mathrm i})/(V_{\mathrm r}^2+V_{\mathrm i}^2)$ and $I_{\mathrm i}=(PV_{\mathrm i}-QV_{\mathrm r})/(V_{\mathrm r}^2+V_{\mathrm i}^2)$ ($I_{\mathrm{real}}$ and $I_{\mathrm{imag}}$ in Fig.~\ref{fig:model}), which is where a data center enters the circuit. Over all nodes and phases, these balances form the algebraic set
\begin{equation}
g_{\mathrm{grid}}(V_{\mathrm r},V_{\mathrm i};P,Q)=0
\label{eq:gridg}
\end{equation}
where $g_{\mathrm{grid}}$ describes the quasi-steady-state behavior of the grid at a time scale of minutes, in the node voltages and the data center loads.

\subsection{Thermal Flows}
The thermal flows of the data center are represented by an RC network, where node voltage represents temperature and current represents heat flow. Each node $i$ with temperature $T_i$ and heat capacity $C_i$ satisfies the heat balance
\begin{equation}
C_i\frac{\mathrm dT_i}{\mathrm dt}=\sum_n g_{in}\,(T_n-T_i)+q_i,
\label{eq:heat}
\end{equation}
where $g_{in}$ is the thermal conductance between node $i$ and a connected node $n$, including the outdoor temperature $T_{\mathrm{amb}}$, and $q_i$ is the net heat input applied directly to node $i$. The model in~\cite{ngwerume2026} includes the temperatures of the IT rack $T_{\mathrm r}$, room air $T_{\mathrm a}$, and building mass $T_{\mathrm m}$, connected to one another and to the outdoor temperature $T_{\mathrm{amb}}$. IT demand is a heat injection at the rack, $q_{\mathrm r}=q_{\mathrm{IT}}$, the building mass has no direct heat input, $q_{\mathrm m}=0$, and cooling is a controlled current source, the air controller, that removes heat from the room, $q_{\mathrm a}=-q_{\mathrm{air}}$.

\subsection{Chiller Control and Power}\label{sec:cool}
\begin{figure*}[t]
\centering
\includegraphics[width=\textwidth]{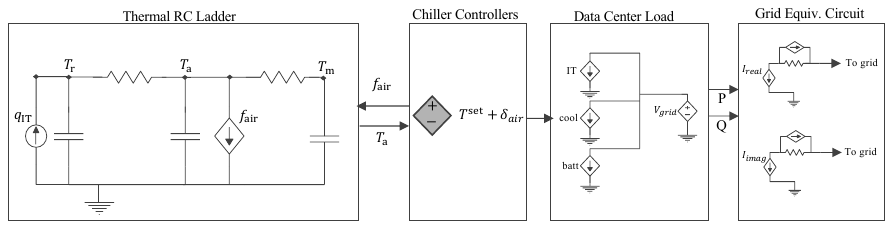}
\caption{Electro-thermal model. The thermal RC ladder is driven by the IT heat $q_{\mathrm{IT}}$ and cooled by controlled sinks (diamonds). The chiller controller turns its monitored temperature and shifted setpoint $T^{\mathrm{set}}+\delta_c$ into a duty $f_c$, which sets the heat removed and the cooling power. IT, cooling, and battery draw the load $P,Q$ at the grid voltage $V_{\mathrm{grid}}$, which sets the currents $I_{\mathrm{real}}$ and $I_{\mathrm{imag}}$ of the grid's equivalent circuits.}
\label{fig:model}
\end{figure*}

The grid couples to the thermal RC model through the cooling infrastructure, which uses electrical power to remove heat from the data center. The chiller controllers are the controlled sources of Fig.~\ref{fig:model} that convert electrical to thermal power. The controller $c$ monitors the temperature $T_c$ and adjusts the cooling duty $f_c\in[0,1]$, the fraction of the chiller's rated cooling capacity in use: $f_c=0$ is no cooling and $f_c=1$ is full rated capacity. Rather than switching directly between off and full capacity, it raises the duty gradually from zero to one over a temperature band of width $\Delta_c$ centered at $T_c^{\mathrm{set}}+\delta_c$. Specifically,
\begin{equation}
f_c=\mathrm{clip}\Big(\tfrac{T_c-T_c^{\mathrm{set}}-\delta_c}{\Delta_c}+\tfrac12,\,0,\,1\Big),
\label{eq:duty}
\end{equation}
where $\mathrm{clip}(z,0,1)$ limits $z$ to the range from 0 to 1. The offset $\delta_c$ shifts the band and is one of the parameters we optimize, with $\delta_c=0$ defining baseline operation. Increasing $\delta_c$ shifts the band to higher temperatures, so the duty is lower or unchanged at any temperature. The duty determines the heat removed from the controller's node, $q_c=f_c\,q_c^{\mathrm{rated}}$, and the electrical power drawn from the feeder,
\begin{equation}
P_{\mathrm{cool}}=\sum_{c\in\mathcal C}f_c\,P_c^{\mathrm{rated}}.
\label{eq:cool}
\end{equation}
An air-cooled facility has $\mathcal C=\{\mathrm{air}\}$. Given the temperatures $T_c$ and offsets $\delta_c$ at a time point, these relations directly determine the duties, heat removed, and cooling power, with no time derivatives. Together they form the algebraic set $g_{\mathrm{cool}}=0$, like the grid equations. Written out for each $c\in\mathcal C$, it consists of $f_c-\mathrm{clip}(\cdot)=0$, with $\mathrm{clip}(\cdot)$ the right side of~\eqref{eq:duty}, $q_c-f_c\,q_c^{\mathrm{rated}}=0$, and $P_{\mathrm{cool}}-\sum_{c}f_c\,P_c^{\mathrm{rated}}=0$.

\subsection{Battery and Coupled System}
Data centers often have on-site batteries that support the grid during high-stress conditions. The stored energy $e_{\mathrm s}(t)$ changes dynamically with the battery power $P_{\mathrm{bat}}(t)$. Charging and discharging have different efficiencies, $\eta_{\mathrm c}$ and $\eta_{\mathrm d}$, represented as
\begin{equation}
\dot e_{\mathrm s}=\eta_{\mathrm c}\max(P_{\mathrm{bat}},0)+\frac{1}{\eta_{\mathrm d}}\min(P_{\mathrm{bat}},0).
\label{eq:battery_power}
\end{equation}
Together with the thermal side, the dynamics have the state-space form
\begin{equation}
\dot x_{\mathrm{dyn}}=f(x_{\mathrm{dyn}},u),\qquad x_{\mathrm{dyn}}=(T_{\mathrm r},T_{\mathrm a},T_{\mathrm m},e_{\mathrm s})
\label{eq:ss}
\end{equation}
where $f$ stacks the right-hand sides: the heat balances~\eqref{eq:heat} for the temperatures and the battery dynamics~\eqref{eq:battery_power} for $e_{\mathrm s}$. The dynamics are driven by the decision variables $u$, which include the temperature setpoint offsets $\delta_c$ and the battery charging and discharging schedule $P_{\mathrm{bat}}$. As a constant-power load shared equally among its phases, the data center draws
\begin{equation}
P=P_{\mathrm{IT}}+P_{\mathrm{cool}}+P_{\mathrm{bat}},\qquad Q=\kappa\,(P-P_{\mathrm{bat}}),
\label{eq:power}
\end{equation}
where $P_{\mathrm{IT}}=q_{\mathrm{IT}}$ and $\kappa=\tan(\arccos \mathrm{pf})$ sets a fixed lagging power factor. The thermal circuit thus reaches the grid through $T_c$, the duties~\eqref{eq:duty}, the cooling power~\eqref{eq:cool}, the load~\eqref{eq:power}, and the load currents of Section~\ref{sec:grid}.

\section{Optimization Problem}\label{sec:opt}
\subsection{Problem Formulation}
We integrate the electro-thermal model into a time-domain optimization over the day, $k=1,\dots,K$, with $K$ time points. The decision variables $u\in\mathbb R^{n_u}$ are the temperature offsets $\delta_c$ of~\eqref{eq:duty} and the stored battery energy $e_{\mathrm s}$ of~\eqref{eq:battery_power}, over the day, which together set the cooling and the charge and discharge schedule. The problem is an optimization with equality constraints given by the DAEs of the model:
\begin{equation}
\begin{aligned}
\min_{u}\;& \mathcal R(u)\\
\text{s.t.}\;& \dot x_{\mathrm{dyn}}=f(x_{\mathrm{dyn}},u),\;\; g(x,u)=0,\\
& h(x,u)\le 0,\;\; u_{\min}\le u\le u_{\max}.
\end{aligned}
\label{eq:opt}
\end{equation}
Here $x$ includes the node voltages in~\eqref{eq:gridg} and the data center unknowns, and $x_{\mathrm{dyn}}$ is its dynamic part in~\eqref{eq:ss}. The equality constraints $g=(g_{\mathrm{grid}},g_{\mathrm{cool}})$ stack the grid equations~\eqref{eq:gridg}, the cooling relations of Section~\ref{sec:cool}, and the power balance~\eqref{eq:power}. The inequality constraints $h\le0$ keep the margins of the operating limits nonnegative at each time point $k$,
\begin{equation}
\begin{gathered}
m^{\mathrm v}_k=v_k-v_{\min}\ge0,\qquad m^{\mathrm a}_{j,k}=T_{\mathrm a}^{\max}-T_{\mathrm a}^{j,k}\ge0,\\
m^{\mathrm r}_{j,k}=T_{\mathrm r}^{\max}-T_{\mathrm r}^{j,k}\ge0,
\end{gathered}
\label{eq:limits}
\end{equation}
where $v_k$ is the lowest per-unit bus voltage over all nodes and phases in~\eqref{eq:gridg}, and $T_{\mathrm a}^{j,k}$ and $T_{\mathrm r}^{j,k}$ are the room-air and rack temperatures of data center $j$ in~\eqref{eq:ss}. The bounds on $u$ are enforced exactly by the solver.

\emph{Limits and barrier.} To enforce the inequality constraints, we employ a relaxed log-barrier function, which replaces the strict inequalities $h\le0$ with the cost:
\begin{equation}
\phi(u)=\sum_{k=1}^{K}\Big[\phi_\mu(m^{\mathrm v}_k)+\sum_j\phi_\mu(m^{\mathrm a}_{j,k})+\sum_j\phi_\mu(m^{\mathrm r}_{j,k})\Big],
\label{eq:phi}
\end{equation}
where the penalty $\phi_\mu$ of a margin $m$ in~\eqref{eq:limits} is a log-barrier, relaxed below the cutoff $m_c=\mu/G$ by its tangent line:
\begin{equation}
\phi_\mu(m)=\begin{cases}-\mu\ln m, & m\ge m_c,\\ -\mu\ln m_c-G\,(m-m_c), & m<m_c,\end{cases}
\label{eq:barrier}
\end{equation}
with $\mu>0$ weighting the barrier and $G>0$ the steepest slope it can have. Because coupling the grid and data centers can make the limits infeasible, we penalize violations in the objective rather than enforce hard bounds. The optimizer then finds solutions even when the limits cannot all be met, and we report the remaining violations. The problem solved is then $\min_u J(u)=\phi(u)+\mathcal R(u)$ with the remaining constraints of~\eqref{eq:opt}.

\emph{Regularization.} The regularizer penalizes offset jumps between consecutive values, which stress the chillers, and battery power above its converter rating:
\begin{equation}
\begin{aligned}
\mathcal R(u)&=w_{\mathrm s}\sum_{j,c,s}\big(\delta_{j,c,s}-\delta_{j,c,s-1}\big)^{2}\\
&\quad+w_{\mathrm b}\sum_{j,s}\big[\,|P_{\mathrm{bat},j,s}|-\bar P_j\big]_+^{2},
\end{aligned}
\label{eq:reg}
\end{equation}
where $\delta_{j,c,s}$ and $P_{\mathrm{bat},j,s}$ are the $s$th values of offset $c$ and of the battery power of data center $j$, $[x]_+=\max\{0,x\}$, $\bar P_j$ is the battery rating, and the excess is in kW. The weights $w_{\mathrm s}$ and $w_{\mathrm b}$ act as incentives or demand response signals on setpoint changes and battery scheduling, respectively.

\subsection{Time-Domain Optimization via Adjoint Gradients}\label{sec:adjoint}
We solve~\eqref{eq:opt} with a first-order method, $u^{(n+1)}=u^{(n)}+\alpha_n d_n$, with step size $\alpha_n$ and descent direction $d_n$, which is built from the gradient $\nabla_u J\equiv\mathrm dJ/\mathrm du$ of the objective $J=\phi+\mathcal R$. This gradient is efficiently computed using time-domain adjoint sensitivity analysis from circuit simulation~\cite{cao2003,director1969,ye2010}. First, we discretize the DAE using backward Euler (BE) with time step $\Delta t$, $x_{\mathrm{dyn},k}=x_{\mathrm{dyn},k-1}+\Delta t\,f(x_{\mathrm{dyn},k},u_k)$. Together with the algebraic constraints $g(x_k,u_k)=0$, this gives at each time point $k$ the algebraic equations
\begin{equation}
F_k(x_k;x_{k-1},u_k)=0
\label{eq:step}
\end{equation}
that define the state vector $x_k$ for the inputs $u_k$. The previous state $x_{k-1}$ enters only through the temperatures and the battery energy. Each data center adds the same number of unknowns and equations to the feeder solve, plus $e_{\mathrm s}$ and its dynamics with a battery, and each step is solved by Newton's method. To compute the gradient, each iteration first runs a forward simulation by solving the BE algebraic constraints~\eqref{eq:step}, keeping the Jacobians of the final Newton--Raphson iteration of every time point. Then, a backward sweep computes a vector of adjoint variables $\lambda_k$, representing the dual variables of $F_k=0$. The adjoint variable at each time point is computed by one linear solve with the transposed converged Jacobian, which is the transpose of the linearized equivalent circuit~\cite{director1969}. With per-step barrier costs $\ell_k$, the adjoint equations are
\begin{equation}
A_k^{\top}\lambda_k=-\nabla_x\ell_k+E^{\top}\lambda_{k+1},\qquad \lambda_{K+1}=0,
\label{eq:adjoint}
\end{equation}
where $A_k=\partial F_k/\partial x_k$ and $E=-\partial F_{k+1}/\partial x_k$. The backward sweep needs only $K$ such solves, independent of the number of controls, adding under 1\% to the forward cost; finite differences would need 565 simulations for the fleet's 564 variables, raising 11~s to about 1.7~h. After computing the vector of adjoint variables, the gradient is a discretized convolution of the forward-in-time sensitivities $\partial F_k/\partial u_i$ with the backward-in-time adjoint vectors $\lambda_k$. At fixed initial temperatures $\xi$, its entries are
\begin{equation}
[\nabla_u J]_i\equiv\left.\frac{\mathrm dJ}{\mathrm du_i}\right|_{\xi}=\frac{\partial\mathcal R}{\partial u_i}+\sum_{k=1}^{K}\lambda_k^{\top}\frac{\partial F_k}{\partial u_i}.
\label{eq:grad}
\end{equation}

\section{Experiments}\label{sec:case}
We evaluate our approach on two PNNL taxonomy feeders~\cite{schneider2008} using synthetic 24-hour feeder-load and outdoor-temperature profiles (9 to 19~\textdegree C; feeder load factor 0.64 to 1.05, peaking at 18:00). We sample the day at $K=288$ time points five minutes apart, and a time point violates the voltage limit when the lowest per-unit voltage over all nodes and phases is below 0.95~pu. Both cases use the illustrative thermal parameters of the public implementation of~\cite{ngwerume2026}. Baseline setpoint $T_c^{\mathrm{set}}$ is 24.5~\textdegree C, with band width $\Delta_c$ of 1.5~K for the air controllers. Thermal parameters and rated powers scale with site size, preserving the time constants. Each data center's IT load is constant at 85\% of its rated IT power with a power factor of 0.97 (assumed). Each data center also has a behind-the-meter battery rated at 25\% of the site's rated IT power. For now we take equal charging and discharging efficiencies, $\eta_{\mathrm c}=\eta_{\mathrm d}=0.95$ (assumed), a round-trip efficiency of about 90\%, and smooth the $\max$ and $\min$ in~\eqref{eq:battery_power} with a $\tanh$ of width 0.5\% of the battery capacity so that the gradients exist. The room air must stay below 27~\textdegree C, the upper end of the American Society of Heating, Refrigerating and Air-Conditioning Engineers (ASHRAE) recommended range~\cite{ashrae2021}, and the rack below 59~\textdegree C, its temperature at full IT load in the model of~\cite{ngwerume2026}. The temperature offsets are bounded to $[-5,\,10]$~K and each battery energy to 10--90\% of its capacity, fixed at 50\% at both day endpoints. The offsets and the battery schedule change every two hours, giving 564 variables with the batteries at the fleet. The weights are $\mu=0.01$, $G=1000$, $w_{\mathrm s}=0.01$ per K$^2$, and $w_{\mathrm b}=100$ per kW$^2$. The optimizer takes an Armijo line search ~\cite{byrd1995}, limited to 200 iterations, and each simulation starts from the end-of-day temperatures. In every reported run the room air and rack stay below their limits and battery power exceeds its rating by at most 0.1\%. The code and data will be made available at~\cite{code}.

We compare four strategies: the baseline (setpoints at $T_c^{\mathrm{set}}$, idle battery), temperature offsets only (optimized $\delta_c$), battery only (optimized $e_{\mathrm s}$), and temperature offsets with the battery.

\subsection{Fleet Case: 12 Data Centers}
\begin{figure*}[!t]
\centering
\includegraphics[width=0.64\textwidth]{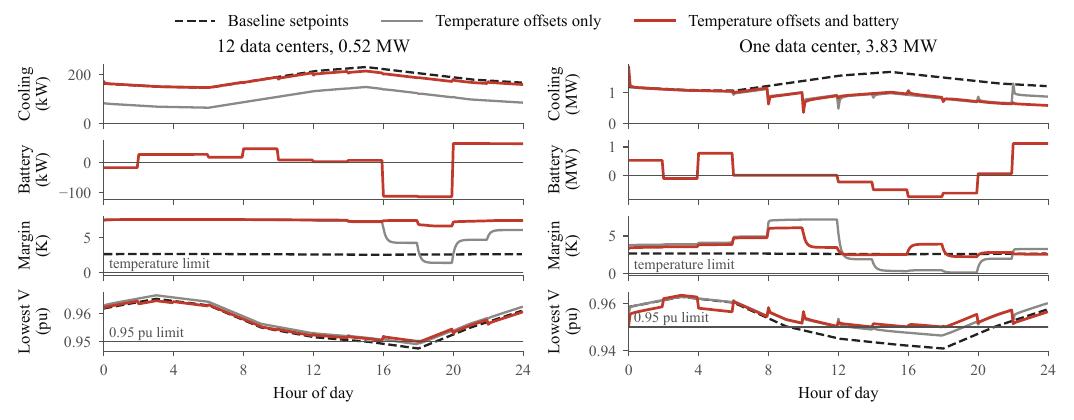}
\caption{The normal day for the 0.52~MW fleet of 12 data centers (left) and one 3.83~MW data center (right) at baseline setpoints, with temperature offsets, and with offsets and batteries (4~h in the fleet, 5~h at the larger site). Rows: cooling power; battery power (positive is charging); smallest margin to the room-air and rack limits (zero is a limit); lowest feeder voltage.}
\label{fig:days}
\end{figure*}

Feeder R1-12.47-4 (12.47~kV, 393 nodes, 50 transformers, one regulator) hosts one data center at each of its 12 three-phase low-voltage load buses, with IT demands of 9 to 75~kW, totaling about 0.52~MW. Each battery has a four-hour duration, the reference duration of~\cite{cole2023}. Together, the 12 batteries are rated 0.15~MW with 0.62~MWh.

Table~\ref{tab:controls} and Fig.~\ref{fig:days} (left) compare the strategies for this fleet. At the baseline setpoints, the lowest voltage falls below 0.95~pu at 47 of the 288 time points, reaching 0.9475~pu at 18:00, while the room air peaks at 24.4~\textdegree C and the rack at 53.3~\textdegree C. Temperature offsets alone eliminate 28 of these violations, raise the lowest voltage to 0.9491~pu, and cut the day's cooling energy by 44\%. The battery alone eliminates 13 violations by shifting demand away from the critical period, and coordinating both eliminates all 47 violating time points.

\begin{table}[t]
\caption{24-h results for the 12-data-center fleet and the 3.83~MW larger site.}
\label{tab:controls}
\centering
\footnotesize
\setlength{\tabcolsep}{3pt}
\renewcommand{\arraystretch}{0.92}
\begin{tabular}{lrrrr}
\toprule
 & Time points & Lowest & Cooling & Cooling at \\
 & below 0.95~pu & V (pu) & (MWh) & 18:00 (kW) \\
\midrule
\multicolumn{5}{l}{\emph{12 data centers, 0.52~MW}} \\
Baseline setpoints & 47 & 0.9475 & 4.40 & 205 \\
Temperature offsets & 19 & 0.9491 & 2.45 & 122 \\
Battery only & 34 & 0.9480 & 4.40 & 205 \\
Offsets, battery & 0 & 0.9500 & 4.22 & 187 \\
\midrule
\multicolumn{5}{l}{\emph{One data center, 3.83~MW}} \\
Baseline setpoints & 141 & 0.9409 & 32.16 & 1497 \\
Temperature offsets & 79 & 0.9464 & 22.52 & 782 \\
Battery only & 159 & 0.9432 & 32.16 & 1497 \\
Offsets, battery & 0 & 0.9500 & 22.11 & 711 \\
\bottomrule
\end{tabular}
\end{table}

\subsection{Larger Site: One Data Center}
We now study a single larger data center, to see its impact on grid stability as opposed to smaller data centers scattered throughout the network. In this experiment, a single data center is connected at a primary bus of feeder R2-12.47-2, with a 1.125~MW, five-hour (5.625~MWh) battery. At 3.83~MW (Table~\ref{tab:controls}), the baseline setpoints leave the lowest voltage below 0.95~pu at 141 of the 288 time points. By coupling the optimization with the grid, we can coordinate temperature and battery schedules to reduce these violations. With the temperature setpoints alone, they fall to 79 time points and the lowest voltage rises to 0.9464~pu. The battery alone leaves 159, more than the baseline, as recharging before midnight adds load while the voltage is still low, though the lowest voltage only dips to 0.9432~pu. Optimizing both aligns the power drawn by cooling with the battery, which discharges from 12:00 to 20:00 at up to 760~kW, and eliminates all violations (Fig.~\ref{fig:days}, right).

\subsection{Capacity Expansion}\label{sec:expansion}
\begin{figure}[t]
\centering
\includegraphics[width=0.92\columnwidth]{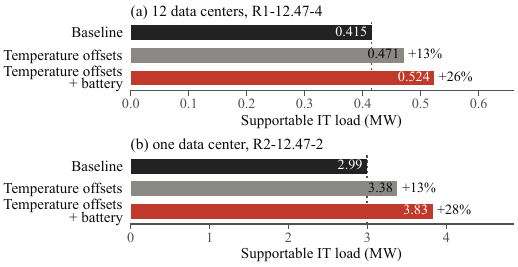}
\caption{Largest IT load each method supports before the lowest voltage falls below 0.95~pu: (a) the fleet and (b) the larger site. Dotted line: baseline limit.}
\label{fig:hosting}
\end{figure}

To quantify how much more IT load each feeder can host, we repeat the baseline, temperature-offset, and combined strategies at larger loads, scaling the 12 data centers together from 0.35 to 0.70~MW and sweeping the single data center from 2.55 to 5.10~MW. We measure the maximum IT load that can be added without voltage violations, taken as the load at which the lowest voltage of the day reaches 0.95~pu. Fig.~\ref{fig:hosting} shows the result. For the fleet the limit is 0.415~MW at the baseline setpoints, 0.471~MW with temperature offsets (13\% more), and 0.524~MW with offsets and batteries (26\% more). At the larger site it is 2.99, 3.38 (13\% more), and 3.83~MW (28\% more). These limits are achieved values, not certified maxima.

\section{Conclusion}
We introduce a coordinated optimization framework that integrates data center thermal management and battery storage directly into three-phase distribution power flow. Unlike conventional approaches that treat data center cooling and storage independently of grid operation, our framework captures their coupled electrical and thermal constraints and uses adjoint gradients to optimize their control setpoints. This enables data centers to actively respond to grid constraints rather than acting as inflexible loads. On a 393-node feeder with 12 data centers, coordinated thermal and battery controls increase the violation-free IT load by 26\%, from 0.415 to 0.524~MW, eliminating all 47 violating time points. On a second feeder, the approach eliminates 141 violating time points and increases the supportable IT load by 28\%, from 2.99 to 3.83~MW, while maintaining room-air and rack temperatures within their limits. These results demonstrate the substantial additional data center capacity that can be accommodated through coordinated thermal and electrical flexibility. The study uses two feeders, a constant IT load, one synthetic day, and the example thermal parameters of~\cite{ngwerume2026}; the schedules and load limits are not provably optimal.

\bibliographystyle{IEEEtran}
\bibliography{refs_v3}

\end{document}